%% file: main.tex
\documentclass[letterpaper,twocolumn,10pt]{article}
\usepackage{usenix2019_v3}

\usepackage{paralist}
\usepackage{csquotes}

\definecolor{codegreen}{rgb}{0,0.6,0}
\definecolor{codegray}{rgb}{0.5,0.5,0.5}
\definecolor{codepurple}{rgb}{0.58,0,0.82}
\definecolor{backcolour}{rgb}{0.95,0.95,0.92}

\usepackage{subcaption}
\usepackage{graphicx}
\usepackage[table,xcdraw]{xcolor}

\usepackage{pifont} 

\usepackage{amssymb} 

\usepackage{listings}

\lstdefinelanguage{x86}{
  morekeywords={xor,mov,WRPKRU,cmp,je,syscall},
  morecomment=[l]{//},
  sensitive=false
}

\definecolor{commentgreen}{RGB}{70,130,70}

\usepackage{tabularray}
\UseTblrLibrary{booktabs}

\usepackage{xspace}
\newcommand{\SYSNAME}{{SBox}\xspace}

\newcommand{\stepfig}[1]{\raisebox{-0.35ex}{\includegraphics[height=2ex]{#1}}}

\begin{document}

\title{\SYSNAME: System Call Interposition for User-Space Sandboxing}

\author{
{\rm Miguel Lourenço\textsuperscript{1}, Rudi Horn\textsuperscript{2}, Matthias Neugschwandtner\textsuperscript{3}, Nuno Santos\textsuperscript{1}, Rodrigo Bruno\textsuperscript{1}}\\[0.5em]
\textsuperscript{1}INESC-ID, Instituto Superior Técnico, University of Lisbon, Portugal\\
\textsuperscript{2}Unaffiliated
\textsuperscript{3}Oracle
}

\maketitle

\input{Abstract}
\input{Section_1}
\input{Section_2}
\input{Section_3}
\input{Section_4}
\input{Section_5}
\input{Section_6}
\input{Section_7}

\bibliographystyle{plain}
\bibliography{main.bib}

\section*{Supplementary Material: Reducing the Virtual Memory of Ghost Arenas}
\input{main-suppl}
\end{document}

%% file: Abstract.tex
\begin{abstract}
User-space sandboxes such as gVisor isolate untrusted code in multi-tenant clouds to support workloads from serverless functions to AI agents. Sandboxes rely on a system call interception layer which must be fast, secure, and support a wide range of unmodified applications.
Yet, existing interception mechanisms face a fundamental trade-off between security and performance, while recent efforts to achieve both fall short of application support, precluding applications written in languages such as Go and JavaScript. We present \SYSNAME, the first system call interception mechanism that provides all three. \SYSNAME routes system calls through a user-space call gate that attaches a secret token to each system call. An in-kernel BPF validator authenticates system call requests and rejects the ones without a valid token. We demonstrate how a single CPU register holding the secret token is enough to root the security properties of the system call interposition layer. As a result, \SYSNAME requires no kernel modifications, MPK, or SUD, and supports unmodified binaries, JIT-compiled code, and the full Linux system call interface. We use \SYSNAME to sandbox FaaS workloads and integrate it into three user-space sandboxes: PKRU-Safe, mbox, and gVisor. Results show that \SYSNAME outperforms the best existing secure system call interception mechanism by up to 1.63$\times$ in FaaS, 2.12$\times$ in mbox, 3.65$\times$ in gVisor, and 4.41$\times$ in PKRU-Safe.
\end{abstract}

%% file: Section_1.tex
\section{Introduction}
\label{sec1}

Production sandboxes such as gVisor~\cite{gvisor} and Sysbox~\cite{sysbox}, as well as research systems such as LITESHIELD~\cite{liteshield}, SKernel~\cite{skernel}, and RContainer~\cite{rcontainer}, interpose a user-space security layer between the application and the host kernel, allowing cloud providers to enforce strong isolation guarantees without requiring a dedicated VM per application instance. These sandboxes are deployed in production at scale: gVisor underpins Google Cloud Run~\cite{cloudrun_env} and GKE Sandbox~\cite{gke_sandbox}, as well as AI-agent platforms such as Modal~\cite{modal} and Tencent's agentic reinforcement learning infrastructure~\cite{gvisor_tencent}, while Sysbox powers Docker's Enhanced Container Isolation~\cite{docker_eci}. User-space sandboxing matters most for multi-tenant platforms with high-density requirements. Function-as-a-Service platforms are the canonical example~\cite{serverless_in_the_wild,sock,firecracker,sebs,photons}. AI agents are another, rapidly growing example: coding and data-analysis agents execute LLM-generated code, shell commands, and third-party tools that cannot be trusted, and each agent session requires its own isolated environment~\cite{sweagent,openhands}. These workloads are also system call intensive: agents repeatedly launch shells, interpreters, compilers, and test suites, stressing file system and process creation. In these settings, sandboxes must be created on demand, packed densely, and run unmodified programs.

A fundamental building block of user-space sandboxing is \textit{system call interception}\footnote{System call interception and system call interposition are used interchangeably in previous papers. We adhere to system call interception when referring to mechanisms that hook and control system call entries and exits. We make no distinction between the two terms. To address the expressiveness of each interception mechanism, we refer to its emulation properties.}. User-space sandboxes rely on system call interception to mediate accesses to kernel-managed resources such as filesystems, networking, memory, and processes. Every system call issued by the guest application must be intercepted, validated, and potentially emulated before reaching the host kernel~\cite{gvisor,liteshield,skernel}. As a result, system call interception directly impacts the security guarantees and performance of cloud sandboxing systems.

Existing system call interception mechanisms focus on attaining security and performance. To ensure applications cannot bypass the sandbox interception layer, secure user-space sandboxes typically enforce mediation at a higher privilege level than the application itself. Mechanisms such as \texttt{ptrace} and \texttt{seccomp} have traditionally been used to build secure user-space sandboxes~\cite{gvisor,mbox} but incur substantial overhead due to additional privilege crossings and context switches between user and kernel space~\cite{cerberus,erim,gvisor,skernel,rcontainer,liteshield}. Our case studies (\S\ref{sec:eval}) report overheads of up to 4.49$\times$, which are prohibitive for modern FaaS and agentic workloads. On the other hand, performance-oriented interception mechanisms move system call interception into user-space through binary rewriting techniques that hook system calls directly within the application address space~\cite{zpoline,syscall_intercept,lazypoline,nexpoline}. However, because interception executes within the same privilege domain as the application itself, binary rewriting techniques alone cannot reliably prevent  compromised programs from bypassing the interception layer through uninstrumented \texttt{syscall} instructions or jump-oriented attacks~\cite{syscall_intercept,zpoline,lazypoline}. 

Recent work combines binary rewriting with Syscall User Dispatch (SUD) to achieve efficient in-process system call interception~\cite{lazypoline}. However, since SUD alone does not provide isolation between the application and the monitor, secure interception requires an additional protection mechanism, commonly Memory Protection Keys (MPK). Although MPK-based solutions provide low interception overhead and strong isolation guarantees~\cite{nexpoline,k23,secpoline}, they introduce hardware dependencies and compatibility restrictions that limit application support and practical deployment. First, MPK does not automatically preserve the monitor's isolation guarantees when handling signals. Consequently, MPK-based sandboxes must mediate signal delivery and restrict the use of \texttt{sigaltstack}~\cite{nexpoline,jenny}. This limits compatibility with applications whose runtimes manage their own signal stacks. Most notably, Go applications cannot run under these monitors because the Go runtime installs an alternate signal stack for every thread it creates~\cite{go_os_signal}. Second, MPK is already used by cloud runtimes to strengthen inter-tenant isolation~\cite{cloudflare_spectre} and to protect JIT compilers in language runtimes, such as V8~\cite{v8_jit}. Additionally, MPK is also used for in-process isolation to mitigate vulnerabilities in external libraries or unmanaged runtimes~\cite{erim,jenny,omniglot,pkru-safe,faastion}. An interception mechanism that relies on MPK to enforce mediation is inherently conflicting with these systems since it needs exclusive access to protection keys that the application also depends on.

We present \SYSNAME,\footnote{The source code will be released once the paper is published.} a system call interception mechanism designed for user-space sandboxes. \SYSNAME does not rely on MPK nor SUD. This leads to three challenges: (\textit{C1}) how to guarantee that system call are always interposed; (\textit{C2}) how to support dynamic code generation and loading; and (\textit{C3}) how to protect the interposer state from untrusted user code. For \textit{C1}, \SYSNAME enforces system call mediation through system call authentication, preventing applications from bypassing the interception layer while avoiding the overhead of kernel-mediated context switches. All system calls are routed through a user-space \textit{call gate} that attaches an authentication token to each system call invocation so that it can be authenticated by a lightweight in-kernel BPF verifier. We demonstrate that secure mediation can be achieved with a single spare CPU register (e.g. \texttt{GSBASE} in x86-64) storing a secret token. Access to this register is only allowed inside the call gate, forcing all system calls to go through \SYSNAME's call gate. For \textit{C2}, \SYSNAME intercepts and patches newly loaded or generated \texttt{syscall} instructions, and also detects sandbox bypass attempts. Finally, \SYSNAME protects the interposer integrity (\textit{C3}) by running it with a \textit{ghost stack} hidden from user code.

\SYSNAME offers wide application support and minimal adoption effort: it requires no kernel modifications, supports both dynamically and statically linked applications, and dynamic (Just-In-Time) code generation, requires no changes to application code, binaries, or libc. Finally, it also does not assume MPK and supports older CPUs. \SYSNAME fully supports the Linux system call interface, including challenging system calls such as \texttt{vfork} and \texttt{execve}. To the best of our knowledge, \SYSNAME is the first fast and secure system call interception engine that has been demonstrated to support languages featuring complex runtimes such as Python, Go, Rust, and JavaScript.  We further illustrate how \SYSNAME supports different user-space sandboxes: an MPK-based sandbox for Rust (PKRU-Safe~\cite{pkru-safe}), a filesystem sandbox (mbox~\cite{mbox}), as well as a user-space kernel sandbox (based on gVisor~\cite{gvisor}) in \S\ref{sec:eval}.

Our evaluation shows that \SYSNAME achieves performance comparable to insecure binary rewriting approaches while preserving strong mediation guarantees. \SYSNAME increases the latency of individual system calls by only $125\,ns$ compared to zpoline. For Redis and Lighttpd, throughput decreases by less than 2\%, compared to up to 68\% with seccomp-based interception. For short-lived Function-as-a-Service (FaaS) applications running on Python, Rust, and Go, \SYSNAME increases latency by only $8.6\%$, compared to $32.1\%$ with seccomp. When used to complement MPK in-process isolation systems, \SYSNAME incurs just 5\% overhead, consistent with the performance target envisioned in the literature~\cite{trust}. Finally, when integrated with mbox~\cite{mbox} and gVisor, \SYSNAME reduces sandboxing overhead by up to $3\times$ and $4\times$, respectively. Furthermore, our evaluation demonstrates that recent techniques in user-space interception such as Secpoline fail to support several existing applications and workloads across Go, Python, and JavaScript. In contrast, our system supports these workloads while replacing kernel-mediated interception mechanisms such as \texttt{ptrace} and \texttt{seccomp}, achieving negligible overhead without compromising security guarantees. 

In sum, this paper provides the following contributions:
\begin{itemize}
\item We characterize existing system call interception techniques and illustrate the main challenges in attaining performance, security, and usability at the same time;
\item We design and implement \SYSNAME, an interception mechanism that avoids context switches and authenticates kernel requests to prevent interception bypass. The solution does not rely on kernel modules, modifications to the kernel, SUD, or MPK;
\item We evaluate the performance, security, and usability of \SYSNAME against state-of-the-art interception mechanisms: it is the only solution we know of capable of securely sandboxing a wide range of applications with minimal performance impact.
\end{itemize}

%% file: Section_2.tex
\section{System Call Interception in the Wild}
\label{sec2}

This section lays down the main requirements for system call interception used in user-space sandboxes and analyzes how existing works fail to address all of them at the same time.

\subsection{Requirements for System Call Interception}
We identify three requirements for interception techniques:

\textbf{R1: Performance} is defined by the number of additional context switches between user- and kernel-space during system call mediation. Since interception lies directly on the execution path of sandboxed applications, mechanisms based on signals, notifications, or repeated kernel traps can substantially increase system call latency~\cite{jenny,zpoline,nexpoline,lazypoline}.

\textbf{R2: Security} is defined by the guarantee that every system call issued by the application traverses the interception layer before reaching the kernel, even if the application is compromised or controlled by a malicious adversary with arbitrary code execution capabilities.

\textbf{R3: Usability} is characterized as the ability to apply extensive and complex mediation logic across a wide variety of runtimes, without restricting application compatibility. This requirement covers two aspects. First, the interception layer must offer full emulation capabilities, allowing the sandbox to inspect or rewrite system call arguments, spoof return values, access thread-local memory, or virtualize kernel resources altogether. Second, the mechanism must run unmodified applications, without relying on customized \texttt{libc} implementations or hardware-based techniques that limit the adoption, or modifications to the kernel and kernel modules that increase the system's attack surface. A mechanism is considered impractical if it overly limits which applications can be sandboxed, or which policies can be enforced on them.

\subsection{Challenges in Meeting All Requirements}
\label{sec:background:challenges}

Satisfying all requirements simultaneously is challenging. Mechanisms focused on secure mediation traditionally rely on costly kernel enforcement, whereas low-overhead user-space approaches often sacrifice either security or usability.

The Linux kernel provides system call interception through mechanisms such as \texttt{ptrace} and \texttt{seccomp}. The former allows a monitoring process to inspect and modify a target process's memory and registers whenever a system call is issued. However, frequent context switches and thread preemption introduce substantial overhead. In contrast, \texttt{seccomp} installs a Berkeley Packet Filter (BPF) program in the kernel to inspect the system call number and arguments. The filter may redirect program execution to a monitoring thread (seccomp-notify), spoof a return value, raise a signal, or immediately terminate the application. Like \texttt{ptrace}, seccomp-notify also incurs substantial overhead due to context switching.

To reduce this overhead, recent approaches move interception into an in-process monitor through symbol overloading (e.g, LD\_PRELOAD), binary rewriting, or modifications to standard libraries~\cite{syscall_intercept,zpoline,lazypoline,k23}. These techniques rely on a common architecture: redirect the application's \texttt{syscall} instructions through an in-process interception layer, reducing interception overhead to that of an ordinary function call and enabling near-native performance. However, such techniques do not support code generation at runtime, statically linked applications, and are susceptible to interception bypass~\cite{secpoline,ibtpoline}.

Secure in-process monitors~\cite{nexpoline,jenny,donky,k23,secpoline} address these security limitations by leveraging Memory Protection Keys (MPK), also known as Protection Keys for Userspace (PKU). MPK extends page-based memory permissions with hardware-managed protection keys, allowing applications to change memory access permissions without modifying page tables. By assigning separate protection keys to application and monitor memory, these approaches isolate monitor state from untrusted application code. Using MPK for in-process monitoring solutions has been explored through combinations with kernel modules, binary rewriting, and direct ISA modifications. However, these solutions introduce several limitations that hinder their practical deployment.

\textbf{Exclusive use of MPK.} MPK-based monitors assume exclusive control over protection keys, preventing applications from using MPK for their own purposes. This assumption is increasingly unrealistic: modern language runtimes such as V8 already use MPK to protect JIT-compiled code~\cite{v8_jit}, while other systems leverage it to isolate language runtimes from vulnerabilities in native libraries~\cite{omniglot,pkru-safe,trust}, or provide efficient memory protection primitives~\cite{libmpk}. Consequently, MPK-based monitors and applications compete for the same limited protection keys~\cite{epk,libmpk}. Supporting such applications requires modifications to both the interception mechanism and the application to coordinate protection-key allocation. Allowing applications to use MPK directly can compromise the isolation enforced by the monitor.

\textbf{Startup overhead.} Beyond the limitations identified in prior work~\cite{pku-pitfalls,cerberus}, our evaluation (\S\ref{sec:eval:faas}) reveals that these protections also introduce a significant startup overhead. Since MPK is unprivileged, monitors must scan executable memory mappings to identify unsafe \texttt{wrpkru} and \texttt{xrstor} instructions that could modify the policy register (PKRU). Eliminating all executable \texttt{xrstor} instructions is particularly challenging, as even glibc's dynamic loader relies extensively on them. Existing MPK-based monitors~\cite{nexpoline,cerberus,secpoline,hodor} address this challenge by placing hardware breakpoints on these instructions and using a \texttt{SIGTRAP} handler to distinguish legitimate executions from attempts to manipulate PKRU. However, x86 processors provide only four hardware breakpoints, so binaries containing more than four such instructions must also temporarily remove execute permissions from the affected pages. Combined with binary scanning and instrumentation, these mechanisms can add hundreds of milliseconds to the application startup, a substantial cost for short-lived serverless workloads that may run for under a second~\cite{serverless_in_the_wild}.

\textbf{Restricted signal handling.} MPK's policy register (PKRU) is reset during signal delivery, potentially exposing sensitive monitor state to untrusted application code. To prevent privilege escalation attacks, MPK-based monitors must therefore virtualize signal delivery and restrict or disable \texttt{sigaltstack}~\cite{nexpoline,jenny}. This requirement conflicts with runtimes that manage their own signal stacks. Most notably, the Go runtime installs an alternate signal stack for every thread it creates and aborts if the operation fails, preventing Go applications from running under these monitors.

In sum, no existing interception mechanism offers performance, security, and usability at the same time. This motivates an alternative approach that preserves the performance and security benefits of in-process interception without imposing restrictions on the application.

%% file: Section_3.tex
\section{\SYSNAME}

\textit{\SYSNAME}\footnote{\SYSNAME is a contraction of Syscall Sandbox.} is a system call interception engine for user-space sandboxing. It introduces a secure call gate that grants access to a secret authentication token upon entering the interception layer. The interception layer supplies the authentication which is then used to validate the system call request by a lightweight in-kernel BPF filter. This authentication mechanism enables secure in-process monitoring without the overhead of additional kernel-mediated context switches.

\subsection{Threat Model}

Our threat model considers the \textit{User Code} (Figure~\ref{sbox-overview}) to be untrusted, as it may contain exploitable vulnerabilities or act with malicious intent. Untrusted code runs for an arbitrary duration, in unprivileged mode, but can contain any instructions and may even generate code dynamically. Attackers issue system call requests, attempting to bypass the sandbox policies enforced by the \textit{Monitor}. \SYSNAME guarantees that all system call requests go through the \textit{Call Gate} and invoke the \textit{Monitor}. The trusted computing base (TCB) comprises the \textit{Call Gate}, the \textit{Sentinel}, the in-kernel \textit{Validator}, and the underlying kernel. We assume that the \textit{Monitor} is correctly implemented: its code is bug-free and all its internal state resides in the dedicated stack and memory store (\S\ref{sec:monitor}). We additionally assume that the \textit{Token} is generated using a cryptographically secure pseudorandom number generator.
Finally, we do not consider hardware faults or fault-injection attacks. Side-channel attacks are also outside the scope of this work; such attacks are orthogonal to our interception mechanism and can be addressed using existing mitigation techniques~\cite{side-channel}. Our threat model and security assumptions are consistent with prior work on secure system call interception~\cite{erim,cerberus,hodor,secpoline}.

\subsection{Design Overview}

\SYSNAME is built around a simple security invariant: the kernel must accept a system call only when it is accompanied by a valid authentication token established by the trusted interception layer. We enforce this invariant by combining a user-space \textit{Call Gate} and an in-kernel BPF \textit{Validator}.

\begin{figure}[t]
    \centering
    \includegraphics[width=\linewidth]{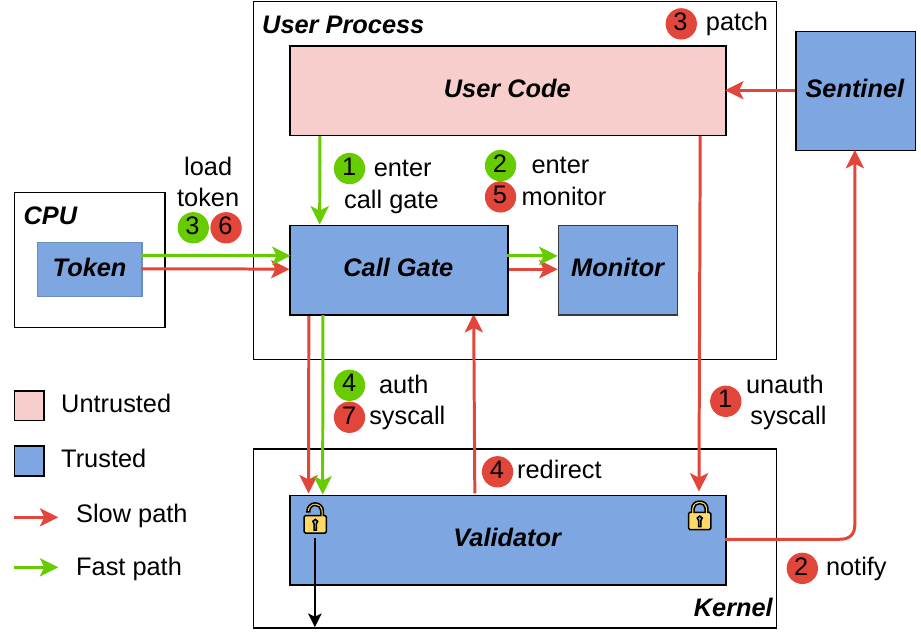}
    \caption{\SYSNAME's system call authentication overview.
    }
    \label{sbox-overview}
\end{figure}

When user code issues a system call for the first time (\stepfig{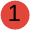} in Figure~\ref{sbox-overview}), the validator is responsible for verifying the presence of the token. If the \texttt{syscall} instruction does not originate from the call gate or lacks a valid authentication token, the validator redirects program execution to the \textit{Sentinel} (\stepfig{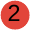}), which patches the \textit{User Code} (\stepfig{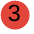}) before control is passed back to the start of the call gate (\stepfig{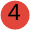}). Then, the call gate invokes the monitor (\stepfig{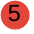}), which handles the original \texttt{syscall} request. The monitor may inspect and modify system call arguments, emulate or deny the call entirely in user space, or invoke different system calls altogether. If the monitor allows the system call, it invokes the \texttt{syscall} instruction at the allowed address (inside the call gate), carrying the loaded authentication token (\stepfig{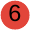}), which the validator verifies (\stepfig{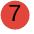}). Future occurrences of an already patched \texttt{syscall} instruction will enter the call gate without incurring any additional context switches (\stepfig{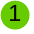}). The call gate runs the monitor (\stepfig{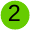}), loads the token (\stepfig{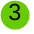}), and issues the system call (\stepfig{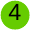}).

The authentication token never leaves the CPU and is never written to user-space memory. Only the call gate is able to access the CPU register where the token is held, and all user code is scanned to guarantee that no instruction is able to access. Our x86-64 prototype uses \texttt{GSBASE}, but we discuss using other registers and targeting other architectures (\S\ref{sec:impl}). Multiple instances of \SYSNAME can share a single CPU since the kernel scheduler saves and restores the CPU state.

\subsection{System Call Authentication}
This section explains how \SYSNAME's authentication guarantees arise from a carefully orchestrated interaction between the user-space call gates and the in-kernel validator.

\begin{figure}[t]
	\centering
    \begin{subfigure}[h]{0.5\columnwidth}
        \centering
        \includegraphics[width=0.95\linewidth]{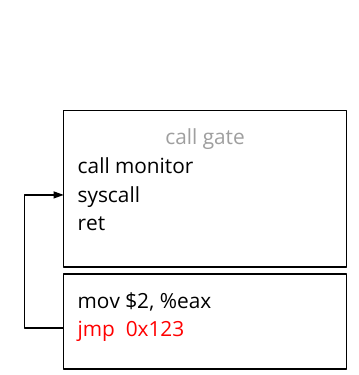}
        \caption{No authentication.}
        \label{no_call_gate}
    \end{subfigure}
    \begin{subfigure}[h]{0.5\columnwidth}
        \centering
        \includegraphics[width=0.95\linewidth]{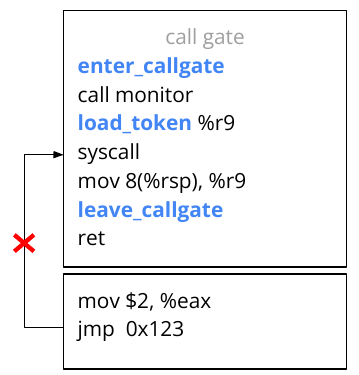}
        \caption{Secure authentication.}
        \label{secure_call_gate}
    \end{subfigure}%
    \caption{Overview of a jump-oriented attack with and without \SYSNAME authentication mechanism. User program tries to execute the \texttt{open} system call by loading the corresponding system call number (2) to the \texttt{rax} register and jumping directly to the \texttt{syscall} instruction provided in the \textit{Call Gate}.}
    \label{hijack_attack}
\end{figure}

\textbf{User-space Call Gate.}
The user-space call gate is invoked upon each system call request. It is composed of 6 main steps, illustrated in Figure~\ref{secure_call_gate}. First, the \texttt{enter\_callgate} updates the token to signal that the system call request has entered the call gate. Second, the monitor is invoked and runs the sandboxing logic. Third, the token is loaded (\texttt{load\_token}) into an available register, \texttt{r9} in this example. Because Linux uses a variable number of arguments depending on the system call, \SYSNAME automatically identifies an unused register and uses it to carry the authentication token (more details in \S\ref{sec:impl}). Fourth, the \texttt{syscall} instruction is issued, carrying the authentication token. Fifth, after the system call returns, the value of \texttt{r9} is cleared. Finally, the \texttt{leave\_callgate} updates the token to signal that the system call request left the call gate.

Any attempt by the user code to bypass the sandboxing mechanism by jumping to the call gate's \texttt{syscall} instruction is detected by the validator since it detects that the token was not loaded. If an attacker jumps into the \texttt{load\_token} instruction, the validator detects that the \texttt{enter\_callgate} was not executed and still denies the system call.

\textbf{In-kernel Validator.}
\label{bpf_verification}
\SYSNAME uses classic BPF (cBPF) to execute a small program in kernel-space that validates system calls. BPF supports only a limited set of instructions and can access only the system call number, arguments, instruction pointer, and system architecture. Furthermore, a BPF program cannot dereference pointers or access other general-purpose registers. cBPF benefits \SYSNAME in three ways. First, the validator does not enlarge the kernel attack surface; second, the validator operates only on a kernel-provided copy of the system call number, arguments, and instruction pointer; third, once installed, seccomp filters cannot be removed or relaxed and are inherited by all child processes. Upon initialization, \SYSNAME loads the validator program (Listing~\ref{lst:bpf-program}), which includes the hardcoded values of the call gate \texttt{syscall} address and the expected secure token value, both used for authenticating system call requests.

\begin{lstlisting}[caption={Simplified in-kernel \textit{Validator} BPF program.},label={lst:bpf-program}]
// Load RIP
BPF_STMT(BPF_LD + BPF_W + BPF_ABS,
  (offsetof(struct seccomp_data, instruction_pointer)))
BPF_JUMP(BPF_JMP + BPF_JEQ + BPF_K, retptr, 0, 3)

// Load R9
BPF_STMT(BPF_LD + BPF_W + BPF_ABS,
  (offsetof(struct seccomp_data, args[5])))
BPF_JUMP(BPF_JMP + BPF_JEQ + BPF_K, token, 0, 1)
BPF_STMT(BPF_RET + BPF_K, SECCOMP_RET_ALLOW)

// Default action (notify Sentinel)
BPF_STMT(BPF_RET + BPF_K, SECCOMP_RET_TRACE)
\end{lstlisting}

\SYSNAME's system call validation collects and verifies the instruction pointer (line 4), and a secret authentication token (line 9). \SYSNAME leverages an unused system call argument and loads the authentication token in the corresponding register (\S\ref{sec4}). System calls are only permitted if the instruction pointer corresponds to the call gate and the token is correct. Otherwise, unauthenticated system calls are elevated to the sentinel, which will either rewrite the \texttt{syscall} instruction or terminate the program in case of a brute-force attempt.

\subsection{Failed Authentication Requests}
\label{patching}

When a system call fails authentication, the validator returns \texttt{SECCOMP\_RET\_TRACE} (Listing~\ref{lst:bpf-program}). The kernel then stops the calling thread before the system call executes and notifies the sentinel, a \texttt{ptrace}-based tracer that supervises the sandboxed application (\stepfig{2-red}). The sentinel inspects the registers of the stopped thread and uses the instruction pointer to distinguish two cases: the system call was issued either by a \texttt{syscall} instruction in user code that has not yet been rewritten, or by the call gate's own \texttt{syscall} instruction with an invalid token.

\textbf{Unpatched system calls.} If the instruction pointer lies outside the call gate, the request originates from a \texttt{syscall} instruction in user code (e.g., in \texttt{libc}) that does not yet enter the interception layer. Routing every such request through the sentinel would add context switches to each system call. Instead, \SYSNAME rewrites the offending instruction so that future executions enter the call gate directly. Following zpoline~\cite{zpoline}, the sentinel atomically replaces the two-byte \texttt{syscall} instruction with an equally sized call instruction that transfers control to the call gate (\stepfig{3-red}). Unlike zpoline, \SYSNAME does not rely on \texttt{LD\_PRELOAD} to rewrite the binary at load time. The sentinel instead patches instructions on demand using the \texttt{PTRACE\_POKEDATA} operation, which writes to the tracee's memory regardless of its page permissions. After patching, the sentinel resumes the thread at the entry of the call gate, which forwards the original request to the monitor (\stepfig{4-red}). Subsequent executions of the patched instruction take the fast path and incur no additional context switches. Because only instructions that are actually executed are patched, this approach supports statically linked binaries and also covers code that is loaded or generated at runtime, such as dynamically loaded libraries and JIT-compiled code.

\textbf{Brute-force attempts.} If the instruction pointer matches the call gate's \texttt{syscall} instruction but the token is invalid, the request cannot result from a legitimate execution of the call gate, since \texttt{enter\_callgate} and \texttt{load\_token} always precede this instruction. Instead, it indicates that user code jumped directly into the call gate. The sentinel treats this as a brute-force attempt to bypass the sandbox and terminates the entire sandbox, including all of its processes: because child processes share the token (\S\ref{sec:impl-register}), terminating only the offending process would let an attacker fork a new child for each guess~\cite{brop}. Each sandbox therefore allows a single attempt, and an attacker can only retry by creating new sandboxes, e.g., by repeatedly invoking functions on a serverless platform. This mirrors online guessing of authenticators and brute-forcing secrets against restarting services~\cite{shacham-aslr,brop}, and the standard defense applies: limiting failed attempts per principal~\cite{nist-800-63b,segvguard}. Unlike denial-of-service traffic, a failed authentication is an unambiguous signal, since a correct execution never reaches the call gate's \texttt{syscall} without a valid token. \SYSNAME therefore reports every failure to the platform, which can throttle or suspend the offending user. 

\subsection{Extending Interception to Process Trees}
\label{sec:process-trees}

The sentinel also ensures that interception covers every process created by the sandboxed application. It configures \texttt{ptrace} to automatically attach to new threads and child processes created through \texttt{clone}, \texttt{fork}, and \texttt{vfork}. These inherit the validator, since seccomp filters are inherited by child processes, and they share or copy the parent's address space, which already contains the call gate and the monitor. In contrast, \texttt{execve} replaces the address space with a new program while preserving the validator. Upon receiving the corresponding \texttt{exec} event, the sentinel injects the call gate and the monitor into the new address space before the new program executes its first instruction. Consequently, an application cannot escape interception by spawning child processes or executing other binaries.

\subsection{Securing the Monitor}
\label{sec:monitor}
The monitor executes in the same address space as user code and an attacker who hijacks the monitor's control flow can jump to \texttt{load\_token} and issue authenticated system calls. \SYSNAME therefore protects the two parts of the monitor that user code could otherwise tamper with: its execution stack and its internal state.

\textbf{Ghost stacks.} If the monitor ran on the application's stack, other application threads could modify that stack while the monitor executes. An attacker could overwrite return addresses to hijack the monitor through return-oriented programming (ROP), or change system call arguments after the monitor has validated them but before they are used, a time-of-check-to-time-of-use (TOCTTOU) attack. To prevent this, \SYSNAME executes the monitor on a separate per-thread stack. We call this the \textit{ghost stack}, because its location is unknown to user code. Upon entering the call gate, \texttt{enter\_callgate} recovers the location of the calling thread's ghost stack, switches execution to it, and prepares the authentication token, while \texttt{leave\_callgate} switches back to the application stack before returning to user code. \SYSNAME also copies the arguments of the intercepted system call to the ghost stack, so that the monitor validates and forwards values that user code cannot modify concurrently.

Each ghost stack is allocated within a large virtual address space region, the \textit{ghost arena}. \SYSNAME uses the secret authentication token to calculate the location of the ghost stack within the arena:  $GhostArena + Token*Size(Stack)$,
where $GhostArena$ is a constant non-secret value that identifies the location of the ghost arena. This value is specific for each thread and is kept in a safe memory store (described below). Similarly to the token, the ghost stack location never leaves the CPU, so it is never written to memory accessible by user code.

Within each arena, only the ghost stack is mapped, so any failed attempt to guess the ghost stack position causes a segmentation fault. The sentinel, which observes every signal delivered to the application, treats a segmentation fault within the arena as an attempt to discover a ghost stack and terminates the application, even if the application installed its own signal handler. \SYSNAME sizes each arena such that the probability of an attacker hitting a valid memory position within a ghost stack is exactly the same as guessing the token. For a token of $T$ bits, the arena size is calculated as $2^T * Size(Stack)$ bytes of virtual memory. Even if the attacker knows the location of the arena, the probability of hitting a valid memory position is $2^{-T}$. The ghost memory size grows with the number of threads, keeping the probability always the same. Following deployed systems with a one-short autentication mechianism, we expect sandboxes to use at least 16-bit tokens~\cite{pac-it-up,pacstack}.

Finally, the monitor rejects system calls that could reveal the arena layout without causing a fault: system calls from user code that reference addresses within the arena (e.g., \texttt{mprotect}, \texttt{munmap}, \texttt{mincore}, or any system call that would fail with \texttt{EFAULT} on an arena address), and accesses to files that expose the address space layout, such as \texttt{/proc/self/maps}.

\textbf{Protected monitor state.} Monitors often need to keep internal state across system calls, such as the application's memory mappings, open file descriptors, or policy decisions. Like the stack, this state resides in the application's address space, and an attacker who corrupts it can cause the monitor to make incorrect decisions. \SYSNAME offers the monitor a simple in-memory store interface to allocate and update memory. Store memory is backed by an in-memory file mapped with \texttt{PROT\_READ}, so the monitor reads its state directly, but no code can modify it through regular memory accesses. Instead, each update is performed through a system call issued from the call gate, which carries the authentication token. User code cannot issue such authenticated updates. Its own system calls are intercepted by the monitor, which rejects any that would modify the store or its permissions, such as writes to the backing file, \texttt{mprotect} or \texttt{mremap} on store pages, and writes through \texttt{/proc/self/mem}. The store thus guarantees the integrity of the monitor's state. The same design can be extended to also provide confidentiality, for instance by mapping the store without read permissions and serving reads through authenticated system calls as well.

%% file: Section_4.tex
\section{Implementation}
\label{sec4}
\label{sec:impl}

This section discusses important implementation aspects: how \SYSNAME stores the authentication token in a secure CPU register (\S\ref{sec:impl-register}), how it passes the token to the kernel as a system call argument (\S\ref{sec:impl-token-arg}), and how it mediates memory mappings to keep untrusted code from accessing that register (\S\ref{sec:impl-mappings}).

\subsection{Securing the Token in a CPU Register}
\label{sec:impl-register}

\SYSNAME stores the authentication token in the x86-64 \texttt{GSBASE} register. \texttt{GSBASE} is per-thread state that the kernel saves and restores on every context switch, so each thread holds its own copy of the token. With the FSGSBASE extension, which Linux exposes to user space since v5.9, user code reads and writes \texttt{GSBASE} directly through the unprivileged \texttt{rdgsbase} and \texttt{wrgsbase} instructions. Because these accesses require no system call, they keep the call gate on the fast path. Reserving \texttt{GSBASE} for \SYSNAME does not interfere with applications. On x86-64 Linux, the C library (e.g., glibc and musl) addresses thread-local storage through \texttt{FS}, as the ABI specifies, and leaves \texttt{GS} unused in user space. Modern language runtimes follow the same convention: HotSpot, V8, CPython, and Rust access thread-local state through the C library or through compiler-generated \texttt{FS}-relative instructions, and the Go runtime installs its own thread-local storage in \texttt{FS}. In the workloads that \SYSNAME targets, we have not encountered uses of \texttt{GSBASE}. Section~\ref{sec:impl-mappings} describes how \SYSNAME prevents untrusted code from accessing the register.

On x86-64, \texttt{GSBASE} provides 47 bits for user-space addressing. Sandboxes can decide how many bits to use for the token as a function of the dedicated virtual address space memory reserved for ghost arenas. For the rest of this section (and in \S\ref{sec:eval}), we use a token with 22 bits and ghost stacks of 16KiB, resulting in 64GiB of virtual memory reserved per arena. In the supplementary material we discuss techniques to minimize the virtual memory consumed by ghost arenas.

\textbf{Call gate operations.} Listing~\ref{lst:gate-macros} shows the x86-64 sequences that implement the call gate operations (Figure~\ref{secure_call_gate}). Before \texttt{enter\_callgate} executes, the system call number and arguments have already been saved on the calling thread's stack, so the sequences can overwrite \texttt{rax} and other registers; after switching to the ghost stack, \SYSNAME copies the arguments to prevent TOCTTOU attacks. The \texttt{enter\_callgate} reads the token, calculates the ghost stack address, and updates \texttt{GSBASE} to signal that the request has entered the call gate. The \texttt{load\_token} sequence reads the token into the register that carries it to the validator. The listing uses \texttt{r9}, which holds the sixth system call argument; in practice, \SYSNAME selects a specific register for each system call (\S\ref{sec:impl-token-arg}). Finally, \texttt{leave\_callgate} restores the \texttt{rsp}, and updates the \texttt{GSBASE} to signal that the request has left the call gate. 

\begin{lstlisting}[float=t,morekeywords={rdgsbase,wrgsbase,shr,shl},caption={Simplified x86-64 implementation of the call gate operations that access the authentication token in \texttt{GSBASE}.},label={lst:gate-macros}]
enter_callgate:
rdgsbase %rax // Read token into rax.
shr $1, %rax // Shift right marks call gate entry.
wrgsbase %rax // Write token to gsbase.
// Write ghost stack to %rsp. Clean temporary registers.

load_token:
rdgsbase %r9 // Read token into %r9 (syscall argument).

leave_callgate:
rdgsbase %rax // Read token into %rax.
shl $1, %rax // Shift left marks call gate exit.
wrgsbase %rax // Write token to gsbase.
// Write orig. stack to %rsp. Clean temporary registers.
\end{lstlisting}

\textbf{Other architectures.} \SYSNAME can be adapted to ARM-based systems with SME support. Such systems provide \texttt{TPIDR2\_EL0}, a register that SME-aware software executing at EL0 can use for thread information. Since this register is not typically used by conventional applications, an ARM implementation could reserve this register for \SYSNAME and prevent untrusted code from accessing it by scanning executable pages for \texttt{mrs} and \texttt{msr} instructions targeting \texttt{TPIDR2\_EL0}. Since AArch64 instructions have a fixed size and are aligned, binary scanning is simpler than x86-64 (\S\ref{sec:impl-mappings}).

\textbf{Alternatives to a dedicated register.} Our current prototype targets 64-bit architectures that support \texttt{rdgsbase} and \texttt{wrgsbase} instructions. On architectures without a suitable spare register, \SYSNAME could reserve a general-purpose register instead. One option is to analyze the application binary to identify a register that the application never uses. Another is to reserve a register at compile time with a compiler flag (e.g., GCC's \texttt{-ffixed-}\textit{reg}), which prevents the compiler from allocating it. Both options have limitations. Binary analysis must also cover code that is loaded or generated at run time. Compiler flags require recompiling the application and its libraries, which \SYSNAME otherwise avoids. In both cases, \SYSNAME would have to prevent untrusted code from accessing the reserved register, which requires scanning for every instruction that uses it rather than for two specific instructions.

\subsection{Passing Token as a Syscall Argument}
\label{sec:impl-token-arg}
\SYSNAME passes the authentication token to the kernel using an unused system call argument. This design avoids introducing a new system call ABI while preserving compatibility with existing applications. In Linux, approximately 95\% of system calls do not consume all six registers at the time of writing. Moreover, we can overload specific system call arguments, whose working size is that of an integer or smaller, to encode the token without changing the system call's effective arguments. For example, \SYSNAME passes the token in the 4th argument of the \texttt{mmap} system call (which is used to hold an integer value for storing flags). Similarly, \SYSNAME passes the token in the 3rd argument of the \texttt{futex} system call (which is used to store a 32-bit futex value). Internally, \SYSNAME dynamically decides which register to use (and how) for each system call during the call gate and in the validator.

For system calls that do not have sufficient unused space, \SYSNAME falls back to the slow path. This fallback preserves correctness without requiring the interception mechanism to alter the system call ABI. However, this is rare and our evaluation already accounts for this overhead. The same applies to systems featuring a 32-bit ISA. \SYSNAME can use the fast path whenever a system call leaves a register unused. Other system calls follow the fallback mechanism.

\textbf{Preventing token disclosure.} Because the token travels in a system call argument, it is visible to interfaces that expose the arguments of in-flight system calls. In particular, \texttt{/proc/<pid>/syscall} reports the number and arguments of the system call that a thread is currently blocked in, which would reveal the token to other threads of the application. \SYSNAME prevents token disclosure through this file.

\subsection{Handling Memory Mappings}
\label{sec:impl-mappings}

\SYSNAME protects the authentication token by preventing untrusted code from accessing \texttt{GSBASE}. User code can access the register through three channels. First, the \texttt{ARCH\_GET\_GS} and \texttt{ARCH\_SET\_GS} operations of \texttt{arch\_prctl} read and write it; \SYSNAME rejects both. Second, \texttt{rdgsbase} and \texttt{wrgsbase} instructions are accessible at ring 3, and thus \SYSNAME needs to prevent unsafe occurrences within user code. To prevent untrusted code from executing these instructions, the monitor must scan all executable pages, enforce $W \oplus X$, and actively mediate memory mappings, similar to prior work in memory isolation~\cite{secpoline,nexpoline,cerberus,erim,hodor,jenny,pegasus}. In particular, \SYSNAME needs to filter \texttt{mmap}, \texttt{mprotect}, \texttt{mremap}, \texttt{process\_vm\_writev(readv)}, and \texttt{personality} to prevent an attacker from introducing executable sequences containing \texttt{rdgsbase} or \texttt{wrgsbase} into the untrusted code. Third, a \texttt{GS}-relative memory access reveals the register indirectly. Hence, upon a memory fault, the sentinel inspects the faulting instruction to check if it is a \texttt{GS}-relative instruction and terminates the application if it is. An alternative would be to strip all \texttt{GS}-relative instructions from executable code.

\textbf{Scanning executable memory.} Whenever an \texttt{mmap}, \texttt{mremap}, or \texttt{mprotect} call would make a region executable, the monitor scans the region for \texttt{rdgsbase} and \texttt{wrgsbase}. Because x86-64 instructions have variable length, an attacker can hide a forbidden instruction inside a longer one and reach it by jumping to an unaligned offset. The scan therefore inspects every byte offset rather than only the boundaries of decoded instructions, as in ERIM~\cite{erim}.

\textbf{Enforcing $W \oplus X$.} Scanning only protects code that cannot change after it is scanned, so the monitor rejects mappings and permission changes that would make a region both writable and executable. Runtimes that support JIT compilation must therefore follow a two-step process: the memory region is first mapped with read-write permissions and later remapped with read-execute permissions, at which point the monitor scans it. Modern engines (such as V8~\cite{v8_jit}) already conform to this model; thus, this restriction has minimal impact on application usability. Access to \texttt{/proc/self/mem}, shared or file-backed executable memory is not allowed in \SYSNAME. This approach is common in projects that enforce in-process memory isolation and prevent unsafe instruction occurrences via binary scanning~\cite{erim,jenny,pegasus}.

\textbf{Instructions spanning mappings.} Finally, \SYSNAME must account for instructions that span across different mappings. In particular, an attacker must not be able to construct a forbidden instruction by manipulating the layout of executable memory regions. For example, the last bytes of one executable region may contain the prefix of a \texttt{rdgsbase} instruction, while the remaining bytes reside at the beginning of a separate executable region. To prevent such attacks, the monitor intercepts memory-related system calls and keeps track of the application's memory mappings for subsequent validation.

%% file: Section_5.tex
\section{Evaluation}
\label{sec:eval}

We evaluate \SYSNAME along the following research questions:

\textbf{Security:} Can \SYSNAME enforce complete mediation in the presence of adversarial applications? (\S\ref{sec:eval:security})

\textbf{System Call Overhead:} What is the overhead of intercepting system calls on the fast and slow paths? (\S\ref{sec:eval:micro})

\textbf{Sandboxing Performance and Usability:} What are the performance impact and usability of \SYSNAME across serverless applications (\S\ref{sec:eval:faas}), user-space sandboxing workloads (\S\ref{sec:eval:pkru}, \S\ref{sec:eval:gvisor}, \S\ref{sec:eval:mbox}), and performance-oriented services (\S\ref{nginx})?

\subsection{Security Analysis}
\label{sec:eval:security}

To evaluate the security guarantees of \SYSNAME, we have carefully implemented Proof of Concept (PoC) exploits by adapting existing PoCs used to validate the integrity of intra-process memory isolation systems~\cite{pku-pitfalls,secpoline}. Additionally, we develop new PoCs that specifically target \texttt{rdgsbase}/\texttt{wrgsbase} instructions, ghost stacks, and monitor state. Table~\ref{tab:pku-pitfalls} summarizes the evaluated attack vectors. The top rows list the existing attacks adapted to our system, while the bottom four rows describe new attacks targeting our architecture. Next, we explain how \SYSNAME preserves its integrity in each case.

\SYSNAME reliably detects and prevents all evaluated PoCs, demonstrating security guarantees against attack vectors previously studied in intra-process memory isolation systems~\cite{jenny,secpoline,cerberus}. In particular, \SYSNAME enforces $W \oplus X$ through strict system call filtering and rejects file-backed and shared-memory mappings that could allow sandboxed applications to access the \texttt{GSBASE} register. It also employs lock-based synchronization to ensure consistent memory mappings and avoid race conditions during scanning. Unlike MPK-based solutions, \SYSNAME is not vulnerable to attacks that exploit \texttt{seccomp} filters, protection keys, or \texttt{sigreturn}. 

\SYSNAME also prevents applications from registering restartable sequences via \texttt{rseq}, but since it is an optional optimization, applications continue to run correctly without it. To prevent TOCTTOU attacks, \SYSNAME copies untrusted data to the ghost stack before the monitor accesses it. The validator protects against unauthenticated system call requests, while the sentinel protects against attacks trying to extract the ghost stack or token during signal delivery. Lastly, high token entropy makes successful guessing impractical. A failed attempt to guess the token or to locate the ghost stack terminates the application, therefore preventing brute-force attacks.

We acknowledge that side-channel attacks could potentially disclose ghost stacks. With a suitable Spectre gadget and high precision timers, an attacker could measure the memory access latency to confirm whether data has been cached or not. While these attacks are outside the scope of our current evaluation, we believe they could be mitigated with coarse-grained timers. Furthermore, stack canaries could provide an additional layer of defense against ROP attacks, complementing ASLR rather than relying on address randomization alone. We leave a systematic investigation of these attacks and their mitigation to future work.

\begin{table}
\centering
\begin{tblr}{
  colspec = {X[l] c},
  row{1} = {font=\bfseries},
  hline{2,14} = {-}{},
}
Attack & Prevented \\
File-Backed and Shared Memory Mappings & \checkmark \\
$W\oplus X$ Violation via Mutable Mappings        & \checkmark \\
Modifying Trusted Mappings & \checkmark \\
Write to Protected Memory via \textit{procfs}  & \checkmark \\
Race Condition During Scanning        & \checkmark \\
Influencing with Seccomp & N/A \\
Protection-Key API Manipulation     & N/A \\
Access Memory via \texttt{process\_vm\_*} & \checkmark \\
\texttt{rseq} Control Flow Hijacking & \checkmark \\
Forging Signal Delivery                       & N/A \\
Execution Context Hijack via \texttt{sigreturn}      & N/A \\
Syscall TOCTTOU Attack & \checkmark \\
Unauthenticated System Call Request & \checkmark \\
Extract Ghost Stack via \textit{procfs} or \texttt{mincore} & \checkmark \\
Corrupt Ghost Stack Return Addresses          & \checkmark \\
Leak Ghost Stack or Token in Signal Frame & \checkmark \\
\end{tblr}
\caption{PKU-Pitfalls attacks and their applicability to \SYSNAME.}
\label{tab:pku-pitfalls}
\end{table}

\subsection{Experimental Setup}
We conduct all experiments on a single machine equipped with an Intel\textsuperscript{\textregistered} Xeon\textsuperscript{\textregistered} Gold 6530 CPU with 64 physical cores and a 2.1 GHz base frequency, 128 GB of DDR5 RAM operating at 5600 MT/s, and Debian 13 with Linux kernel 6.12. We disable hyperthreading and turbo boost. For the FaaS applications, we use Python 3.13.5, Node.js 27.0.0 (jitless), Rust 1.97.1, and Go 1.27.0. For the web service workloads, we use Lighttpd 1.4.85 and Redis 8.10.1.

We compare \SYSNAME against three system-call interception baselines representing different interception approaches: Secpoline~\cite{secpoline}, which represents MPK-based interception; \texttt{seccomp}-notify (hereafter, \texttt{seccomp}), a kernel-mediated, cross-process mechanism for validating system calls that does not support emulation; and \texttt{ptrace}, a general-purpose tracing mechanism that provides extensive control over the traced process at a higher performance cost. We exclude Jenny~\cite{jenny} because its implementation requires changing the kernel's \texttt{sys\_call\_table} function pointers through a kernel module, which is no longer supported by the kernel configuration and version used in our evaluation~\cite{sys_call_table_pointers}.

\subsection{System Call Interception Overhead}
\label{sec:eval:micro}

We quantify the latency overhead of intercepting individual system calls, as a way to isolate the performance impact of \SYSNAME, specifically the impact of ghost stacks, copying system call arguments, and writing to secure \textit{Monitor} state. We measure two representative system calls. First, we use \texttt{getpid}, one of the fastest Linux system calls and a common reference point in prior work~\cite{zpoline,secpoline,nexpoline}, to expose the overhead of the interception mechanism itself. Second, we use \texttt{mmap}, which exercises additional monitor logic to ensure that memory mappings do not violate the sandbox's security invariants, such as by introducing writable and executable memory or dangerous instructions.

For each benchmark, we execute 10,000 consecutive system calls and report the average latency across 20 runs. We separately report the first invocation as the \emph{cold} path and the remaining invocations as the \emph{warm} path. This distinction captures both the one-time setup cost and the steady-state interception overhead.

Table~\ref{table:getpid} compares the latency of system call interception across the evaluated baselines. We observe that the first invocation incurs substantially higher latency for both \SYSNAME and Secpoline due to the binary rewriting. In contrast, \texttt{getpid} warm invocations approach vanilla (native execution) performance: \SYSNAME increases latency by only 125ns, compared with 327ns for Secpoline. \texttt{ptrace} incurs the highest steady-state overhead because it traps on both system call entry and exit, whereas \texttt{seccomp} traps only on system call entry. The relative overhead of \texttt{mmap} is higher, as expected, because \SYSNAME performs additional security checks and state management for memory-mapping operations. Overall, \SYSNAME substantially reduces the steady-state cost of system-call interception compared with cross-process mechanisms while retaining complete mediation.

\begin{table}
  \centering
  \begin{tblr}{
      colspec={l|r|r|r|r},
      row{1}={font=\bfseries},
      column{1}={font=\itshape},
    }
      & \SetCell[c=2]{c} getpid (ns)
  & & \SetCell[c=2]{c} mmap (ns)
  & \\
  & Cold & Warm & Cold & Warm \\
      \hline
      vanilla & 1,230 & 184 & 13,702 & 3,156 \\
      \textbf{sbox} & 37,735 & 309 & 57,773 & 4,241 \\
      secpoline & 48,118 & 511 & 59,040 & 6,281 \\
      seccomp & 16,562 & 7,230 & 26,114 & 10,019 \\
      ptrace  & 25,148 & 12,900 & 36,723 & 15,990 \\
    \end{tblr}
  \caption{System call latency for \texttt{getpid} and \texttt{mmap} for the 1st invocation (cold) and the next 9,999 invocations (warm).}
  \label{table:getpid}
\end{table}

\subsection{Application Performance and Support}
\label{sec:eval:faas}

\begin{figure*}[t!]
  \centering
  \includegraphics[width=0.8\textwidth]{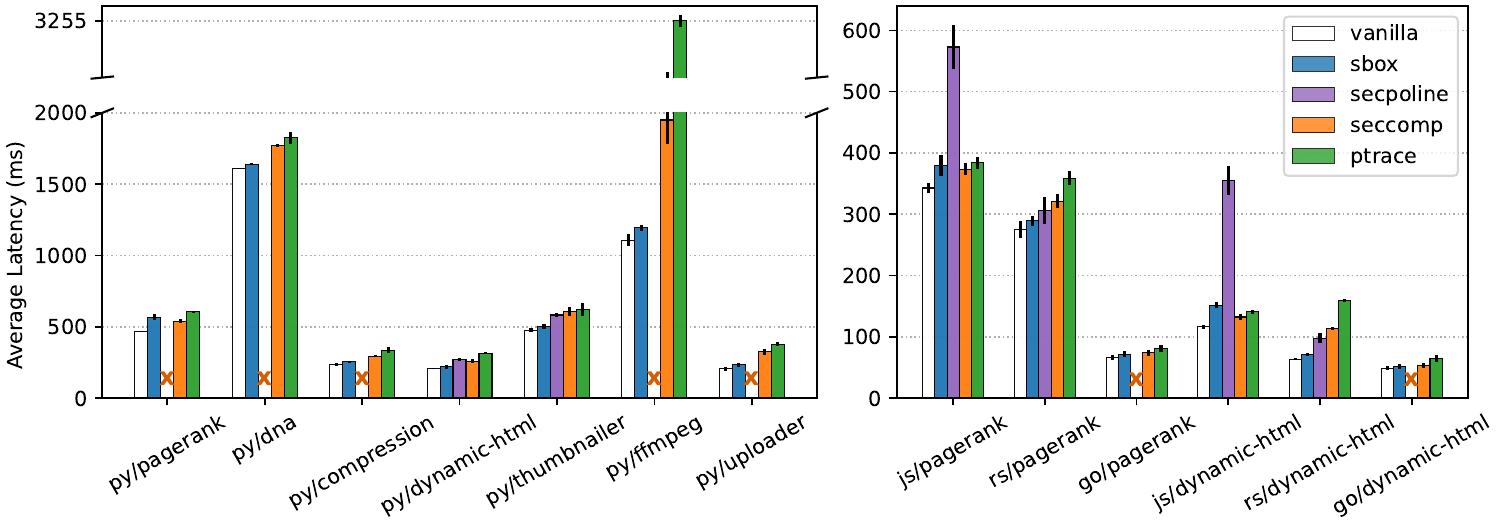}
  \caption{End-to-end latency of FaaS workloads in various runtimes, including Python, Node.js, Rust, and Go.}
    \label{fig:eval:faas}
\end{figure*}

We evaluate the performance impact of the different interception mechanisms on FaaS applications using SeBS, a popular benchmark suite~\cite{photons,sebs,faasnap}. SeBS covers a wide set of workloads, from web applications and utilities to scientific computing and computationally intensive multimedia processing.

Figure~\ref{fig:eval:faas} (left) illustrates the latency of the Python functions. \SYSNAME provides the lowest overhead across the evaluated interception mechanisms, remaining close to vanilla (native execution) with an average overhead of 7.75\%. The exception is \textit{pagerank}, where \texttt{seccomp} slightly outperforms \SYSNAME. This benchmark uses OpenMP for multithreading and incurs frequent thread synchronization; because \SYSNAME performs additional work when handling \texttt{clone}, this synchronization amplifies our overhead. Secpoline fails to complete several of the Python benchmarks due to incompatibilities with the x86-64 stack red zone.

Figure~\ref{fig:eval:faas} (right) compares \textit{pagerank} and \textit{dynamic-html} across Node.js, Rust, and Go. \SYSNAME provides the lowest overhead for most configurations, with an average overhead of 12\% relative to vanilla. Its overhead is more pronounced for short-lived functions, where binary-scanning costs represent a larger fraction of total execution time. This effect is particularly visible for \textit{dynamic-html} in Rust and Node.js. The Node.js binary is approximately $20\times$ larger than the Rust binary, resulting in a correspondingly higher scanning overhead. Secpoline is particularly affected by this startup cost because its instrumentation must additionally scan for \texttt{wrpkru} and \texttt{xrstor} instructions. For \textit{pagerank} and \textit{dynamic-html} in Node.js, Secpoline incurs 67\% and 206\% overhead, respectively. Finally, Secpoline cannot execute any of the Go benchmarks because Go relies on \texttt{sigaltstack}, which is incompatible with Secpoline's MPK-based monitor policies.

\subsection{Case Studies}
In this section, we demonstrate the flexibility and expressiveness of \SYSNAME's mediation logic through several case studies.

\textbf{Securing MPK-based Systems.}
\label{sec:eval:pkru}
Intra-process isolation with MPK is an attractive solution to protect against out-of-bounds memory accesses and to mitigate vulnerabilities in language runtimes. Several works have proposed using MPK to protect Rust code from unsafe foreign libraries~\cite{omniglot,pkru-safe,trust}, and MPK has also been used to protect memory segments in WebAssembly~\cite{pkuwa,swivel}. While these systems rely on MPK to enforce in-process memory isolation, 
they assume system call interception can be performed by a \texttt{ptrace}- or \texttt{seccomp}-based monitor to prevent attacks that exploit the memory protected by MPK~\cite{pku-pitfalls}. However, these interception techniques may heavily impact performance. 

We demonstrate that \SYSNAME can be used to sandbox PKRU-Safe~\cite{pkru-safe}, while enforcing system call filters to prevent privilege escalation attacks within the application. PKRU-Safe is a framework that isolates heap memory during native code execution, integrated in the Rust runtime. To evaluate the system, we use four representative serverless functions ported to Rust with native library dependencies, stressing the need for MPK-based isolation. In this scenario, \SYSNAME prevents foreign libraries from exploiting the system call interface to access the Rust heap. Importantly, \SYSNAME requires no source code changes to PKRU-Safe.
 
\begin{figure*}
\renewcommand{\figurename}{Fig.}
\captionsetup{
    justification=centering,
    singlelinecheck=false,
    skip=2pt
}
\centering
\begin{minipage}{.27\textwidth}
  \centering
  \includegraphics[width=\linewidth]{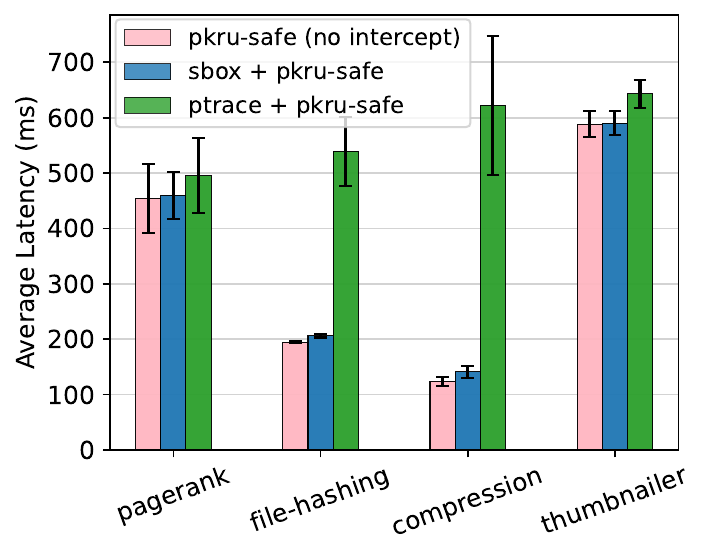}
  \captionof{figure}{Latency of PKRU-Safe sandbox with and without MPK system call policies.}
  \label{fig:eval:pkru-safe}
\end{minipage}%
\begin{minipage}{.26\textwidth}
  \centering
  \includegraphics[width=\linewidth]{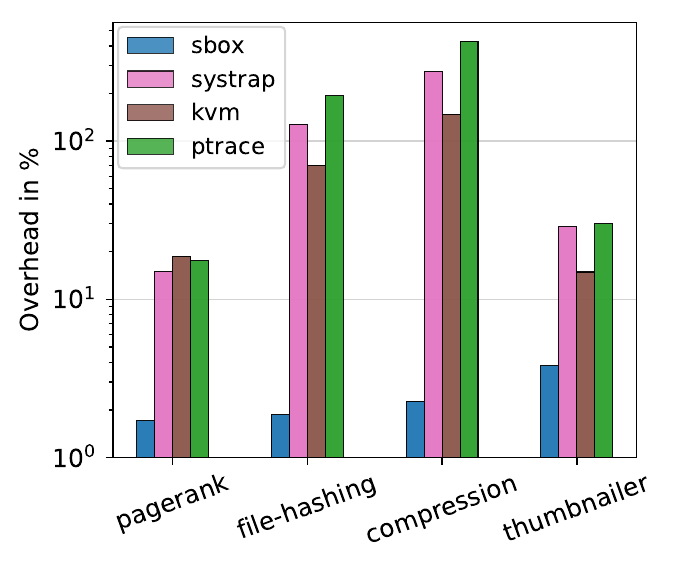}
  \captionof{figure}{User-space kernel performance normalized to unsandboxed execution.}
  \label{fig:eval:gvisor}
\end{minipage}
\begin{minipage}{.19\textwidth}
  \centering
  \includegraphics[width=\linewidth]{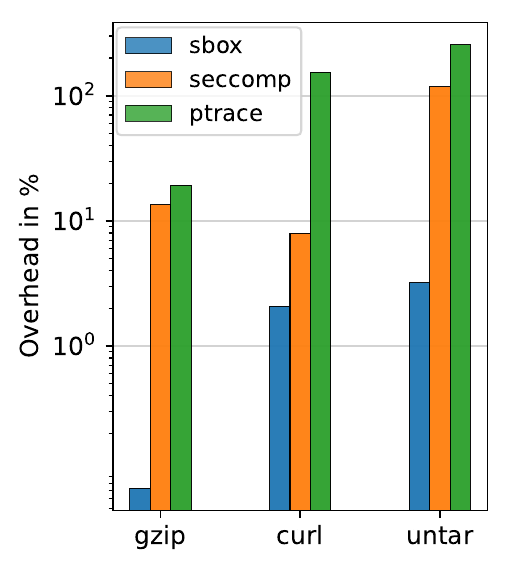}
  \captionof{figure}{Mbox perf. normalized to unsandboxed execution.}
  \label{fig:eval:mbox}
\end{minipage}
\begin{minipage}{.27\textwidth}
  \centering
  \includegraphics[width=\linewidth]{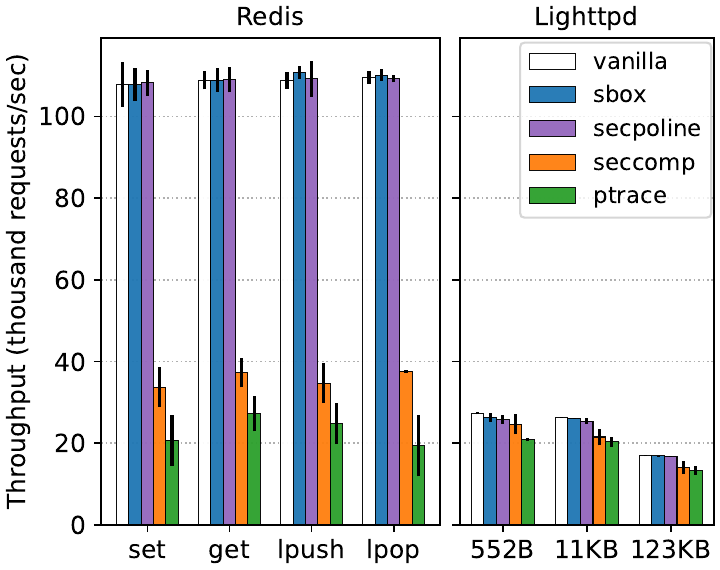}
  \captionof{figure}{Throughput of Redis and Lighttpd with and without system call interception.}
  \label{fig:eval:throughput}
\end{minipage}
\end{figure*}

Figure~\ref{fig:eval:pkru-safe} illustrates the performance overhead of enforcing system call policies alongside MPK-based isolation using \SYSNAME and \texttt{ptrace}. Note that Secpoline makes exclusive use of MPK and therefore cannot be used to sandbox PKRU-Safe. Similarly, \texttt{seccomp} does not have access to the PKRU register and thus cannot distinguish between application components based on their protection keys. \SYSNAME increases overhead, on average, by 5\% compared to the default PKRU-Safe configuration (which is vulnerable to MPK bypass attacks). On the other hand, \texttt{ptrace} increases overhead by 349\%. The difference is particularly noticeable in \texttt{syscall}-heavy workloads such as \textit{file-hashing} and \textit{compression}.

\textbf{User-Space Kernel.}
\label{sec:eval:gvisor}
To characterize the performance requirements of a fast and secure interception mechanism, we compare the different gVisor backends using the same functions from the previous case study. Because gVisor is a complex system, we use simplified versions of these functions to isolate the cost of system call interception. Each function is statically linked and invokes at most 18 distinct system calls (the most frequently invoked system calls being \texttt{read}, \texttt{write}, \texttt{brk}, \texttt{fstat}, \texttt{open}, and \texttt{close}). We measure execution time after namespace creation, excluding setup costs and thereby focusing on the overhead introduced by interception. To further isolate this overhead, we incorporate a subset of gVisor's sandboxing functionality in \SYSNAME, including virtualized file-descriptor tables and lazy memory mappings. The goal is not to reproduce the full functionality of gVisor, but rather to provide a controlled environment for evaluating the potential performance gains of moving system call monitoring into the application process.

Figure~\ref{fig:eval:gvisor} shows that the overhead of gVisor's systrap backend varies substantially with the frequency of system call invocations. For the compute-intensive \textit{pagerank} and \textit{thumbnailer} functions, systrap incurs overheads of approximately 14.9\% and 28.8\%, respectively. In contrast, \textit{file-hashing} and \textit{compression} perform substantially more \texttt{read}/\texttt{write} operations and experience overheads exceeding $2.27\times$ and $3.73\times$, respectively. This disparity illustrates the performance cost of the context switches required for interception. In comparison, \SYSNAME's overhead remains below 3.8\% across all four functions. These results indicate that in-process interception can substantially reduce monitoring overhead, particularly for short-lived workloads with frequent system call activity, while enabling secure, low-overhead user-space sandboxing.

\textbf{Filesystem Sandbox.}
\label{sec:eval:mbox}
We evaluate the performance overhead of \SYSNAME when implementing a filesystem sandbox. We port the monitoring logic of mbox~\cite{mbox} to \SYSNAME. Mbox is a lightweight sandboxing utility that protects host filesystems and restricts network access for non-root users. In particular, it monitors file-related system calls to construct an isolated fakeroot environment and supports two interception backends: \texttt{ptrace}, which traps all system calls, and \texttt{seccomp}, which selectively traps security-sensitive calls such as \texttt{open}, \texttt{access}, and \texttt{mkdir}. We move mbox's interception layer to \SYSNAME's in-process \textit{Monitor}, preserving its security policies and sanitization logic while leveraging \SYSNAME's system call authentication mechanism to ensure complete mediation. We do not evaluate mbox with Secpoline, since its current implementation does not support \texttt{syscall} argument pointer dereferencing.

We evaluate the performance overhead of the various interception backends using three representative workloads: \textit{gzip}, \textit{curl}, and \textit{untar}. Results in Figure~\ref{fig:eval:mbox} are normalized to native (unsandboxed) execution. The \textit{gzip} workload compresses the Linux kernel 7.1 source tree and combines substantial CPU computation with frequent system call activity. Despite issuing a large number of file-related system calls, its execution time is primarily determined by compression, allowing \SYSNAME to limit the overhead to below 1\%. In comparison, mbox's \texttt{seccomp} backend incurs 13.5\% overhead due to the large number of system calls that need to be examined through the slower cross-process monitor. The \textit{curl} workload downloads a 1 GB file from a local server and therefore emphasizes network activity while making relatively fewer file-related system calls. As a result, the \texttt{seccomp} backend incurs a smaller 7.9\% overhead, compared to 2\% for \SYSNAME. The \textit{untar} workload extracts the Linux kernel source tree and generates the highest frequency of file-related system calls among the evaluated applications, placing substantial pressure on the interception path. Here, \texttt{seccomp} increases execution time by 118\%, whereas \SYSNAME incurs only 3\% overhead.

\textbf{Redis and Lighttpd.}
\label{nginx}
Finally, we evaluate the performance of \SYSNAME when sandboxing performance-oriented web services, which have also been used as evaluation workloads in prior work~\cite{zpoline,nexpoline,secpoline,k23,jenny}. The goal is to demonstrate that \SYSNAME approaches native performance once \texttt{syscall} instructions have been patched and execute entirely through the fast path. We use Redis, a popular in-memory cache, and Lighttpd, a lightweight HTTP web server, as representative workloads. For Redis, we use \texttt{redis-benchmark}~\cite{redis_benchmark}, distributed as part of the Redis source tree, to generate requests and evaluate four operations: \texttt{set}, \texttt{get}, \texttt{lpush}, and \texttt{lpop}. Because these operations do not invoke system calls requiring additional sandbox mediation, there is little difference in performance between \SYSNAME and Secpoline, with both performing close to vanilla. We use \texttt{ab} to benchmark Lighttpd, issuing 1M requests with a concurrency level of 10 and repeating each experiment across five runs.

Unlike the Redis workloads, each Lighttpd request requires establishing a connection and reading the requested file, resulting in substantially more system call activity. As shown in Figure~\ref{fig:eval:throughput}, \SYSNAME incurs a 3.7\% performance overhead when serving content of  552 bytes, compared with 5.7\% for Secpoline. As the response size increases, the relative overhead of all system call interception mechanisms decreases due to the lower system call frequency.

%% file: Section_6.tex
\section{Related Work}
\textbf{Hybrid kernel- and user-space sandboxing.} Several sandboxing systems combine kernel-level enforcement with user-space monitoring. Ostia~\cite{ostia} introduces a delegating architecture in which a kernel module enforces a static security policy and redirects selected operations to a separate user-space agent, avoiding TOCTTOU vulnerabilities associated with conventional syscall filtering. ReMon~\cite{remon} combines an in-process monitor with a cross-process monitor, using a modified kernel to generate secure tokens and delegate interception to either monitor. Similarly, gVisor's systrap mechanism~\cite{gvisor} uses \texttt{seccomp} to trap system calls and communicate requests to its user-space Sentry through signals and shared memory. While these approaches reduce the complexity of system call mediation, they retain kernel dependencies, leading to context switching overhead.

\textbf{In-process binary rewriting.} Recent approaches reduce context switching overhead associated with system call interception by redirecting system calls to in-process monitoring routines via binary rewriting. Zpoline~\cite{zpoline} replaces \texttt{syscall} instructions with indirect calls to a user-space trampoline, while Lazypoline~\cite{lazypoline} uses lazy rewriting to discover \texttt{syscall} instructions at runtime, including those generated dynamically. However, they do not support statically linked applications, and are vulnerable to interception bypass. K23~\cite{k23} further addresses correctness issues in existing rewriting techniques through offline analysis and runtime validation. More recently, IBTpoline~\cite{ibtpoline} addresses compatibility with Intel's Indirect Branch Tracking (IBT) by rewriting \texttt{syscall} sites to target IBT-compliant trampolines. Its current prototype, however, only patches code available at load time and requires cooperation from JIT engines to support dynamically generated \texttt{syscall} instructions.

\textbf{Hardware-assisted in-process isolation.} Several systems leverage hardware support (e.g., MPK) to protect in-process monitors from untrusted application code. Donky~\cite{donky} proposes ISA modifications to forward protection key violations to an in-process monitor, bypassing the kernel and eliminating overhead due to context switching. ERIM~\cite{erim} combines MPK with binary scanning to prevent applications from circumventing isolation, while Jenny~\cite{jenny} provides comprehensive system call filtering for MPK-based systems. Nexpoline~\cite{nexpoline} combines MPK with \texttt{seccomp} or Syscall User Dispatch (SUD) to implement secure system call interception through binary rewriting. Finally, Secpoline~\cite{secpoline} introduces a self-contained in-process sandbox and a meta-monitor to support expressive monitoring logic while preserving isolation. Despite their different designs, these approaches rely on hardware-assisted isolation mechanisms, introducing additional hardware dependencies and, in the case of MPK-based systems, the limitations discussed in \S\ref{sec:background:challenges}.

%% file: Section_7.tex
\section{Conclusion}
\SYSNAME shows that secure and fast system call interception can maintain wide application compatibility. By attaching a token to each system call and validating it with an in-kernel BPF program, \SYSNAME enforces complete mediation without kernel modifications or MPK, and runs unmodified Python, Go, Rust, and JavaScript applications.

%% file: main-suppl.tex
\label{sec:arena-vm}
Each thread's ghost arena reserves $2^{22} \cdot S = 64$\,GiB of address space. The reservation has no access permissions and therefore consumes no physical memory, but the address space itself is limited. On x86-64 Linux with 4-level paging, a process has 128\,TiB of user address space, so a sandbox can hold fewer than 2,048 arenas, and 1,024 threads already reserve half of the address space. Larger tokens make this worse, since each additional bit doubles the size of an arena. This section describes how \SYSNAME can be extended so that the reserved address space grows with the number of threads that are inside the gate at the same time, rather than with the total number of threads.

\textbf{Observation.} A thread uses its ghost stack only between \texttt{enter\_callgate} and \texttt{leave\_callgate}. Outside the gate, the ghost stack holds no live data since the monitor keeps its state in the protected store (\ref{sec:monitor}). Moreover, all threads of a sandbox share $T$, so the ghost stack occupies the same slot in every arena. A thread can therefore run on the ghost stack of any arena, and arenas can be pooled and lent to whichever thread enters the gate.

\textbf{Arena pool.} Instead of one arena per thread, the sentinel reserves a pool of $N$ arenas. As in the base design, each arena maps only slot $T$, and the protected store records the address $A_i$ of every arena in the pool. The highest word of each ghost stack serves as a lock, which is zero while the arena is free, and the stack starts below it. Because the lock lies inside the ghost stack, its address encodes $T$ and is as hidden from user code as the stack itself.

\textbf{Acquiring an arena.} After \texttt{enter\_callgate} has restored $T$ in \texttt{GSBASE}, the gate searches the pool for a free arena. For each candidate arena, it computes $\mathit{ghost}_i(T) = A_i + T \cdot S$, and tries to set the lock with an atomic compare-and-swap (\texttt{lock cmpxchg}). The first compare-and-swap that succeeds gives the thread exclusive use of that ghost stack, and the gate switches \texttt{rsp} to it. To limit contention, threads start the search at different arenas and probe the remaining ones in a fixed order.

\textbf{Releasing an arena.} \texttt{leave\_callgate} clears the lock after its last access to the ghost stack and before it switches back to the user stack. Because arenas are aligned to $S$, the lock is the highest word of the $S$-aligned block that contains \texttt{rsp}, so the gate needs no additional state to find it. Another thread can acquire the arena as soon as the lock is cleared: the releasing thread no longer accesses the stack and replaces \texttt{rsp} immediately afterwards.

\textbf{Thread exit and process creation.} A thread can stop running while it holds an arena: a thread that calls \texttt{exit} never returns from the gate. The sentinel, which stops every exiting thread, reads the thread's \texttt{rsp}, which points into the arena the thread holds, and clears its lock with \texttt{PTRACE\_POKEDATA}. Similarly, a child created by \texttt{fork} inherits a copy of the pool in which the arenas held by the parent's other threads remain locked, so the sentinel clears every lock in the child except the one held by the child's own thread. Threads created with \texttt{CLONE\_VM} need no arena of their own: the sentinel places them directly at the user's return address, and they acquire an arena from the pool when they first enter the gate.

\textbf{Security.} Pooling does not change the probability that a probe finds a ghost stack. Every arena in the pool, free or in use, maps exactly one slot, slot $T$, so a probe anywhere in the pool hits a ghost stack with probability $2^{-22}$, as in the base design (\ref{sec:monitor}). The gate only runs the monitor on a stack in an arena recorded in the protected store, which user code cannot modify; otherwise, user code could add an arena in its own memory and make the monitor run on a stack it controls. The search adds memory accesses and branches between writing $T$ to \texttt{GSBASE} and switching \texttt{rsp}. An attacker that enters the loop with its own registers can only make the gate access slots of pool arenas, which fault unless they equal $T$, or memory that the attacker already controls.

\textbf{Cost and limits.} When the first compare-and-swap succeeds, which is the common case, pooling adds one atomic instruction on entry and one store on exit. A thread keeps its arena while it is blocked in a system call that the monitor issued. The pool therefore needs one arena per thread that is inside the gate, including blocked threads, and the reserved address space is proportional to the peak number of such threads rather than to the total number of threads. In the worst case, when every thread blocks inside the gate at the same time, the pool grows to one arena per thread, which is what the base design reserves. Orthogonally, processors with 5-level paging extend the user address space to 64\,PiB, 512 times more, which Linux makes available to applications that pass \texttt{mmap} address hints above 128\,TiB.